\documentclass[prd,twocolumn,superscriptaddress,nofootinbib,floatfix]{revtex4-2}

\usepackage{graphicx,color,dcolumn,booktabs,bm}
\usepackage{float}
\usepackage{amsmath,amssymb}
\usepackage{txfonts}
\usepackage{leftindex}
\usepackage{ulem}
\usepackage{feynmf}   
\usepackage{slashed}  
\usepackage{cases}
\usepackage{color}
\usepackage{multirow}
\usepackage{threeparttable}
\usepackage{epstopdf}
\usepackage{enumerate}
\usepackage[dvipsnames]{xcolor}
\definecolor{CiteBlue}{RGB}{45,52,151}
\usepackage[colorlinks=true,
            citecolor=CiteBlue,
            anchorcolor=red,
            menucolor=red,
            linkcolor=CiteBlue,
           filecolor=red,
            runcolor=red,
            urlcolor=CiteBlue,
            frenchlinks=red]{hyperref}
\usepackage{appendix}
\usepackage{orcidlink}

\graphicspath{{Figures/}}

\begin{document}

\title{Phase-Space Reprocessing of Freeze-In Dark Matter by Dark-Sector Interactions}

\author{Junyi Qiu}
\email{jyqiuytu@s.ytu.edu.cn}

\author{Xuewen Liu\orcidlink{0000-0001-7481-4662}}\email{xuewenliu@ytu.edu.cn}

\author{Bin Zhu}\email{zhubin@mail.nankai.edu.cn}

\affiliation{Department of Physics, Yantai University, Yantai 264005, China}

\begin{abstract}

The momentum distribution of freeze-in (FI) dark matter
(DM) can be substantially modified by subsequent
dark-sector interactions. 
We consider a dark sector in which DM annihilation populates a relativistic bath, with the same interaction also mediating elastic scattering between DM and the bath. 
We investigate the interplay
between chemical conversion and kinetic redistribution
by solving the momentum-dependent Boltzmann equation
for DM coupled to the dark-sector energy equation.
Moments of the individual collision terms reveal how
momentum-dependent chemical depletion and elastic
scattering contribute to the nonmonotonic evolution
of the characteristic comoving momentum.
Dark-sector
reprocessing can significantly enhance the late-time
velocity dispersion, with elastic scattering contributing
to further momentum redistribution after the abundance
has stabilized. 
We also quantify the effect on the mass--warmness relation
using the velocity-equivalent thermal warm dark matter
(WDM) mass.
Along the parameter trajectories considered, matching the 
late-time root-mean-square speed of a $5.7~\mathrm{keV}$ 
thermal WDM relic requires a DM mass of  $51.4~\mathrm{keV}$ 
for pure FI and $139.1~\mathrm{keV}$ with dark-sector reprocessing.

\end{abstract}

\maketitle

\newcommand{\vect}[1]{\boldsymbol{#1}}

\section{Introduction}

The cosmological properties of dark matter (DM) are
determined not only by its mass and relic abundance
but also by its momentum distribution.
This is particularly relevant for light DM produced
through freeze-in (FI), in which feeble interactions
with the Standard Model (SM) thermal bath generate
a DM population that never reaches thermal equilibrium
with the visible sector~\cite{Hall:2009bx,Bernal:2017kxu}.
The resulting nonthermal momentum distribution
depends on the underlying production processes and
can significantly affect the formation of cosmological
structures on small scales.
Consequently, cosmological constraints on thermal
warm dark matter (WDM) cannot, in general, be directly
translated into mass bounds on nonthermal
DM~\cite{Dvorkin:2020xga,DEramo:2020gpr,
Decant:2021mhj,DEramo:2025jsb}.

The momentum distribution relevant for structure
formation, however, need not be determined by the
FI production process alone.
Even when DM couples only feebly to the SM bath,
interactions within the dark sector can be sufficiently
efficient to reshape its momentum distribution and
modify its relic abundance. 
Such effects arise in a variety of scenarios, including reannihilation, hidden-sector freeze-out, the dark sink mechanism~\cite{Chu:2011be,Cheung:2010gj,Hambye:2019dwd,Bhattiprolu:2023akk,
Bhattiprolu:2024dmh}, and other mechanisms encompassing non-thermal particle injection and subsequent conversion~\cite{Krnjaic:2017tio,Dvorkin:2020xga,Cervantes:2026cfq}.

An important aspect of such dynamics is the interplay
between chemical and kinetic evolution. 
Number-changing reactions control the DM abundance
and redistribute energy among different species,
whereas elastic scattering can modify the momentum
distribution without changing the particle number.
The two processes can operate on different timescales
\cite{Binder:2021bmg,Profumo:2025uvx}.
Phase-space studies have examined the role of elastic
scattering in FI and freeze-out~\cite{Du:2021jcj} and the
effects of departures from kinetic equilibrium in
sequential FI~\cite{Chatterjee:2026mkh}.
Related studies have traced the effects of conversion on
the momentum distributions of two DM
species~\cite{Chatterjee:2025vdz} and followed the
distributions of both DM and its mediator in a secluded
sector~\cite{Myers:2026njv}. 
Elastic scattering with a relativistic species can
delay kinetic decoupling and slow the cooling of
nonrelativistic DM~\cite{Bringmann:2016ilk,
Binder:2017rgn}.
For DM produced through FI with dark sector interactions, 
however, the momentum distribution and the dark-bath temperature 
can evolve simultaneously as particles are injected and converted
within the dark sector. 
Determining the resulting velocity dispersion therefore
requires understanding how the individual collision
processes redistribute energy and momentum throughout
the evolution.

In this work, we investigate these effects in a
simplified dark sector containing a stable DM
particle $\chi$ and a light relativistic species
$\phi$.
During and after FI, $\chi$ can undergo chemical conversion $\chi\chi\leftrightarrow\phi\phi$ and elastic scattering $\chi\phi\leftrightarrow\chi\phi$. 
We refer to their combined
effect as dark-sector reprocessing. 
We solve the momentum-dependent Boltzmann
equation for DM coupled to the dark-sector energy
evolution, without imposing a thermal ansatz on
the DM distribution. 
We compare pure FI with and without dark-sector reprocessing at fixed relic abundance. 
We use moments of the collision terms to disentangle the effects of injection, conversion, and scattering on the phase-space distribution, with particular emphasis on the characteristic comoving momentum.

We find that dark-sector reprocessing can substantially
enhance the late-time root-mean-square (RMS) velocity of DM
relative to pure FI at fixed DM mass and relic abundance.
In particular, elastic scattering with the relativistic
dark-sector bath can continue to slow the cooling of DM
after its abundance has stabilized. The final velocity
dispersion therefore depends on both the chemical
evolution of DM and the duration of kinetic energy
exchange within the dark sector. 
By characterizing the cosmological warmness in terms of the velocity-equivalent thermal WDM mass, we show that, along the parameter trajectories considered, the physical DM mass required to attain the RMS
velocity of a $5.7~\mathrm{keV}$ thermal WDM relic
increases from $51.4~\mathrm{keV}$ for
pure FI to $139.1~\mathrm{keV}$ with dark-sector
reprocessing.
This result illustrates how the chemical and kinetic history of nonthermal DM can substantially modify its mass--warmness relation.

The remainder of this paper is organized as follows.  Section~\ref{sec:framework} introduces the FI source and dark-sector interactions. Section~\ref{sec:BE} presents the Boltzmann equations and numerical method. We analyze the evolution of the DM distribution in Sec.~\ref{sec:phase_space_reprocessing} and discuss DM warmness and dark radiation in Sec.~\ref{sec:warmness}. We conclude in Sec.~\ref{sec:conclusions}.

\section{Freeze-in production and dark-sector interactions}
\label{sec:framework}

Our primary aim is to investigate how dark-sector
interactions reshape the momentum distribution of
freeze-in DM. To this end, we describe FI production
through an effective thermal collision operator with
specified production kinematics, leaving the microscopic
origin of the visible-sector portal open.

\subsection{Freeze-in production}
\label{subsec:fi_source}

We describe DM production through a representative
thermal $2\rightarrow2$ process~\cite{DEramo:2017ecx,DEramo:2020gpr},
\begin{equation}
\label{eq:FI_process}
B+B\rightarrow\chi+\chi,
\end{equation}
where $\chi$ denotes the DM particle. We use a single
effective scalar $B$ to represent the visible bath in
the FI collision operator~\cite{Kahlhoefer:2026fpf}.
In this description, $B$ makes no separate contribution
to the background energy or entropy density.
In the Maxwell--Boltzmann (MB) approximation, the
corresponding thermal weight is
\begin{equation}
\label{eq:B_equilibrium_distribution}
f_B^{\rm eq}(p,T)=e^{-E_B/T},
\qquad E_B=\sqrt{p^2+m_B^2},
\end{equation}
where $T$ is the visible-sector temperature.

As a benchmark for infrared-dominated FI, we take a
momentum-independent squared matrix
element~\cite{DEramo:2020gpr,Du:2021jcj,Huang:2023jxb},
\begin{equation}
\label{eq:FI_matrix_element}
|\mathcal M_{\rm FI}|^2=\lambda_{\rm FI}^2,
\end{equation}
where $\lambda_{\rm FI}$ is the effective dimensionless
production coupling. At fixed $T$, the thermal weights
and two-body kinematics then determine the shape of the
injection spectrum. 
We choose $m_B=2m_\chi$ throughout the mass scan.

Starting from an initially negligible dark-sector
population, we generate the DM distribution dynamically
through the collision operator of
Eq.~\eqref{eq:FI_process}. The same operator determines
the particle number and energy injected into the dark
sector, without prescribing an initial DM spectrum.
This simplified source therefore specifies the
production kinematics while avoiding the need for
a specific ultraviolet realization of the portal.

In the FI regime, the portal interactions are too weak
to bring DM into equilibrium with the visible bath.
For the momenta that dominate production, we work in
the regime
\begin{equation}
\label{eq:freezein_condition}
f_\chi(p,t)\ll f_\chi^{\rm eq}(p;T)
\equiv e^{-E_\chi(p)/T},
\end{equation}
where $E_\chi(p)=\sqrt{p^2+m_\chi^2}$.
We additionally assume that elastic interactions
associated with a microscopic realization of the
visible-sector portal have a negligible effect on
the DM distribution. A sufficient condition is

\begin{equation}
\label{eq:visible_kinetic_decoupling_condition}
\Gamma_{\chi B}^{\rm el}\ll H,
\end{equation}
where $\Gamma_{\chi B}^{\rm el}$ denotes the corresponding
scattering rate in a UV-realization of the
portal and $H$ is the Hubble expansion rate.
Our quantitative results refer to this representative
FI source and these assumptions.

\subsection{Chemical conversion and kinetic redistribution}
\label{subsec:dark_interactions}

The dark sector contains two real scalar fields:
the stable DM particle $\chi$ and a light species
$\phi$, which is taken to be massless in the numerical
analysis \cite{Bhattiprolu:2023akk}. The stability of $\chi$ is ensured by a
$Z_2$ symmetry, $\chi\to-\chi$.
The relevant dark-sector Lagrangian is
\begin{equation}
\label{eq:dark_sector_lagrangian}
\begin{aligned}
\mathcal L_D={}&
\frac12(\partial_\mu\chi)(\partial^\mu\chi)
-\frac12m_\chi^2\chi^2
+\frac12(\partial_\mu\phi)(\partial^\mu\phi)
\\
&-\frac12m_\phi^2\phi^2
-\frac{\lambda_{\rm DS}}{4}\chi^2\phi^2
+\mathcal L_{\phi,\mathrm{self}},
\end{aligned}
\end{equation}
where $\mathcal L_{\phi,\mathrm{self}}$ denotes the
self-interactions of the light species.
The quartic interaction induces the chemical
conversion and elastic scattering processes
\begin{align}
\chi+\chi&\leftrightarrow\phi+\phi,
\label{eq:chemical_reprocessing}
\\
\chi+\phi&\leftrightarrow\chi+\phi,
\label{eq:kinetic_reprocessing}
\end{align}
with tree-level squared matrix elements
\begin{equation}
\label{eq:dark_matrix_elements}
|\mathcal M_{\chi\chi\leftrightarrow\phi\phi}|^2
=
|\mathcal M_{\chi\phi\leftrightarrow\chi\phi}|^2
=\lambda_{\rm DS}^2.
\end{equation}
Identical-particle symmetry factors are included
separately in the collision operators.
The same quartic interaction links annihilation and
elastic scattering in studies of late kinetic
decoupling~\cite{Bringmann:2016ilk}.

Chemical conversion changes the DM abundance and
redistributes energy between the two dark-sector
species. The regime in which the forward reaction
depletes the DM population corresponds to the
Dark Sink scenario~\cite{Bhattiprolu:2023akk,
Bhattiprolu:2024dmh}. We retain the reversible
reaction, including the possibility of repopulating
DM through inverse conversion.
Elastic scattering, in contrast, conserves the
DM particle number while redistributing momentum
and energy. Although both channels are controlled
by the same microscopic coupling, their dynamical
roles differ because of their collision kinematics
and dependence on the particle distributions.

We assume that the self-interactions of the light
species maintain both internal kinetic and chemical
equilibrium over the epochs of interest.
In particular, sufficiently efficient number-changing
self-interactions allow us to neglect its chemical
potential. In the collision integrals, we employ
the MB approximation
\begin{equation}
\label{eq:phi_equilibrium_distribution}
f_\phi^{\rm eq}(p;T_D)
\simeq e^{-E_\phi(p)/T_D},
\end{equation}
where $E_\phi(p)=p$ in the massless limit and $T_D$
is the temperature of the light bath.
No thermal ansatz is imposed on the DM distribution,
and its kinetic state need not be characterized
by $T_D$. 
The processes relevant to our analysis are thus
\begin{equation}
\label{eq:framework_summary}
\underbrace{BB\rightarrow\chi\chi}_{\text{injection}},
\quad
\underbrace{\chi\chi\leftrightarrow\phi\phi}_{\text{chemical}},
\quad
\underbrace{\chi\phi\leftrightarrow\chi\phi}_{\text{kinetic}}.
\end{equation}
For each DM mass, we compare pure FI
($\lambda_{\rm DS}=0$) with interacting FI
($\lambda_{\rm DS}\neq0$), adjusting the FI coupling
separately to reproduce the reference relic abundance
$\Omega_\chi h^2=0.12$~\cite{Planck:2018vyg}.

\section{Phase-space Boltzmann equation}
\label{sec:BE}

We solve for the DM distribution $f_\chi(t,p)$ and the total
dark-sector energy density $\rho_D$ to determine how the
$\phi$ bath and DM evolve together. In a homogeneous and
isotropic Universe, the Boltzmann equation for $\chi$ reads
\begin{equation}
\label{eq:full_fBE}
E_\chi\left(\frac{\partial}{\partial t}
-Hp\frac{\partial}{\partial p}\right)f_\chi
=C_{\rm FI}+C_{\rm chem}+C_{\rm scatt},
\end{equation}
where $p$ is the physical momentum, $E_\chi=\sqrt{p^2+m_\chi^2}$,
and $H=\dot a/a$ is the Hubble rate. The number-changing term
$C_{\rm FI}+C_{\rm chem}$ accounts for FI and
$\chi\chi\leftrightarrow\phi\phi$, while
$C_{\rm scatt}$ describes elastic scattering of $\chi$ and $\phi$. 
In the MB approximation we neglect
Bose enhancement in the collision integrals, retaining the
full momentum dependence of $f_\chi$.

We use $x=m_\chi/T$ as the time variable, where $T$ is
the visible-sector temperature. Then $\dot x=x\bar H$,
with $\bar H=-\dot T/T$. Following
Ref.~\cite{Bhattiprolu:2024dmh}, we assume approximate
conservation of the total comoving entropy $a^3s$,
where $s=(2\pi^2/45)g_s(T,T_D)T^3$ includes contributions
from both sectors. This gives
\begin{equation}
\label{eq:visible_entropy_clock}
\bar H=
\frac{H}{\displaystyle 1+\frac{T}{3g_s}
\left(\frac{\partial g_s}{\partial T}
+\frac{\partial g_s}{\partial T_D}\frac{dT_D}{dT}\right)}.
\end{equation}
Here $dT_D/dT$ is evaluated along the coupled solution.
This approximation neglects entropy production when
relating $T$ to $a$. 
The dimensionless comoving momentum~\cite{Binder:2021bmg}
\begin{equation}
\label{eq:comoving_momentum_definition}
q\equiv g_s^{-1/3}\frac{p}{T}
\end{equation}
is then proportional to $ap$ and remains constant under free
redshifting. At fixed $q$, Eq.~\eqref{eq:full_fBE} becomes
\begin{equation}
\label{eq:fBE_comoving_x}
\left.\frac{\partial f_\chi}{\partial x}\right|_q
=\frac{C_{\rm FI}+C_{\rm chem}+C_{\rm scatt}}{x\bar H E_\chi}.
\end{equation}
Multiplying by $x$ gives the derivative with respect to
$\ln x$ used in Sec.~IV.

\subsection{Number-changing processes}
\label{subsec:phase_space_equation}

The FI collision term describes the production of DM
from the visible-sector bath through
$BB\to\chi\chi$ and the corresponding inverse reaction.
Assuming a Maxwell--Boltzmann distribution for $B$ at
temperature $T$, we obtain
\begin{subequations}
\label{eq:pair_collision_reduced}
\begin{equation}
\label{eq:FI_collision_reduced}
\begin{aligned}
\frac{C_{\rm FI}(p_1)}{E_1}
={}&\frac{1}{2\pi^2}\int_0^\infty dp_2\,p_2^2\,
\langle\sigma v_{\rm M}\rangle_{\theta,{\rm FI}}\\
&\times\big[e^{-(E_1+E_2)/T}
-f_\chi(p_1)f_\chi(p_2)\big].
\end{aligned}
\end{equation}
During the main production epoch, the DM occupation
numbers are much smaller than their equilibrium values
at the visible-sector temperature for the momenta
that dominate FI production. The collision term is
therefore dominated by $BB\to\chi\chi$. At later times,
the inverse reaction is further suppressed by the
kinematic threshold associated with $m_B>m_\chi$.
We nevertheless retain both contributions in the
numerical evolution.

For the dark-sector conversion
$\chi\chi\leftrightarrow\phi\phi$, both directions of
the reaction can be important, depending on the DM
distribution and the temperature of the $\phi$ bath.
Taking $\phi$ to be in thermal equilibrium at $T_D$
with negligible chemical potential, we obtain

\begin{equation}
\label{eq:DS_collision_reduced}
\begin{aligned}
\frac{C_{\rm chem}(p_1)}{E_1}
={}&\frac{1}{2\pi^2}\int_0^\infty dp_2\,p_2^2\,
\langle\sigma v_{\rm M}\rangle_{\theta,{\rm DS}}\\
&\times\big[e^{-(E_1+E_2)/T_D}
-f_\chi(p_1)f_\chi(p_2)\big].
\end{aligned}
\end{equation}
\end{subequations}
In Eq.~\eqref{eq:DS_collision_reduced}, inverse conversion
$\phi\phi\to\chi\chi$ replenishes DM and forward conversion
$\chi\chi\to\phi\phi$ depletes it. We evaluate their
contributions to the momentum moments separately in Sec.~IV. 
For $m_\phi=0$, the conversion kernel is proportional to
$1/(E_1E_2)$ (Appendix~\ref{app:number_changing}).
The forward loss rate per particle thus scales as $1/E_1$
at fixed time, favoring the depletion of low-momentum DM.

\subsection{Elastic scattering}
\label{subsec:elastic_scattering}

For $\chi\phi\leftrightarrow\chi\phi$, let $E$ and
$\tilde E$ denote the incoming and outgoing DM energies.
The collision term is
\begin{equation}
\label{eq:scat_collision_final}
\begin{aligned}
\frac{C_{\rm scatt}(p)}{E}
={}&\frac{1}{2\pi^2}\int_0^\infty
d\tilde p\,\tilde p^2\,\overline W_\phi(p,\tilde p;T_D)\\
&\times\big[e^{-(E-\tilde E)/(2T_D)}f_\chi(\tilde p)\\
&\hspace{2em}-e^{(E-\tilde E)/(2T_D)}f_\chi(p)\big].
\end{aligned}
\end{equation}
The kernel $\overline W_\phi$ is symmetric under
$p\leftrightarrow\tilde p$ (Appendix~\ref{app:elastic_scattering}).
Exchanging the two momenta in the gain term shows that
it cancels the loss term upon integration,
\begin{equation}
\label{eq:elastic_number_conservation}
g_\chi\int\frac{d^3\boldsymbol p}{(2\pi)^3}
\frac{C_{\chi\phi}(p)}{E}=0.
\end{equation}
Elastic scattering can thus change the momentum distribution
even when the comoving DM number has stabilized.

\subsection{Dark-sector temperature and numerical evolution}
\label{subsec:dark_energy_balance}

The DM number density, energy density, and pressure follow
directly from $f_\chi$,
\begin{equation}
\label{eq:chi_phase_space_moments}
\begin{aligned}
n_\chi&=\frac{g_\chi}{2\pi^2}
\int_0^\infty dp\,p^2 f_\chi(p),\\
\rho_\chi&=\frac{g_\chi}{2\pi^2}
\int_0^\infty dp\,p^2 E_\chi f_\chi(p),\\
P_\chi&=\frac{g_\chi}{6\pi^2}
\int_0^\infty dp\,\frac{p^4}{E_\chi}f_\chi(p),
\end{aligned}
\end{equation}
where $g_\chi=1$ for real scalar DM. Including the
$\phi$ bath gives
\begin{equation}
\label{eq:dark_sector_rho_pressure}
\begin{aligned}
\rho_D&=\rho_\chi[f_\chi]+\rho_\phi^{\rm eq}(T_D),\\
P_D&=P_\chi[f_\chi]+P_\phi^{\rm eq}(T_D).
\end{aligned}
\end{equation}
We use MB statistics in the collision integrals and
the Bose--Einstein equation of state for the equilibrium
bath of one massless real scalar,
\begin{equation}
\label{eq:phi_energy_pressure}
\rho_\phi^{\rm eq}(T_D)=\frac{\pi^2}{30}T_D^4,
\qquad P_\phi^{\rm eq}=\frac13\rho_\phi^{\rm eq}.
\end{equation}

Chemical conversion and elastic scattering transfer energy
between $\chi$ and $\phi$. Their contributions cancel when
we sum the two energy equations, leaving
\begin{equation}
\label{eq:dark_sector_energy_density_x}
\frac{d\rho_D}{dx}
=\frac{C_{\rm FI}^\rho-3H(\rho_D+P_D)}{x\bar H},
\end{equation}
where the net energy transfer through the FI portal is
\begin{equation}
\label{eq:freeze_in_energy_collision}
C_{\rm FI}^\rho=g_\chi\int\frac{d^3\boldsymbol p}{(2\pi)^3}
C_{\rm FI}(p).
\end{equation}

In taking the energy moment of Eq.~\eqref{eq:full_fBE},
the energy weight cancels the factor $1/E_\chi$ in the
collision rate. The inverse reaction in
Eq.~\eqref{eq:FI_collision_reduced} makes the net energy
transfer depend on $f_\chi$ as well as $T$.

Dark-sector interactions determine how the two species
share this energy. Conversion of nonrelativistic $\chi$
particles into relativistic $\phi$ particles transfers
rest-mass energy to the bath. Elastic scattering can return
some of this energy to the remaining DM particles. The
direction of net energy transfer through scattering depends
on both $f_\chi$ and $T_D$.


We integrate Eqs.~\eqref{eq:fBE_comoving_x}
and~\eqref{eq:dark_sector_energy_density_x} together using
an implicit trapezoidal method. At each step we compute
$\rho_\chi$ from the current distribution and determine
the bath temperature from
\begin{equation}
\label{eq:dark_sector_temperature_relation}
\rho_\phi^{\rm eq}(T_D)=\rho_D-\rho_\chi[f_\chi].
\end{equation}
The updated $T_D$ enters the inverse conversion and
elastic scattering terms. 
We track the yield $Y=n_\chi/s$ and define the DM kinetic
temperature by $T_\chi=P_\chi/n_\chi=\frac{g_\chi}{3n_\chi}
\int\frac{d^3\boldsymbol p}{(2\pi)^3}
\frac{p^2}{E_\chi}f_\chi(p)$ even away from
kinetic equilibrium. 


\section{Dark-sector reprocessing of freeze-in dark matter}
\label{sec:phase_space_reprocessing}

At fixed DM mass and final relic abundance, We compare pure FI (referred to as the FI case) with FI in the presence of dark-sector reprocessing (referred to as the DS case). 
We first establish how these processes modify the abundance, thermal history, and momentum distribution. We then examine the chemical and kinetic timescales and resolve the evolution of the momentum moments into contributions from individual collision processes. Finally, we quantify the additional momentum redistribution that takes place after the DM abundance has effectively frozen.

\subsection{Relic abundance and dark-sector thermal history}
\label{subsec:rep_abundance_history}

We begin with a benchmark DM mass of $m_\chi=10\,\mathrm{keV}$.
The pure FI and DS couplings are specified by
$(\lambda_{\rm FI},\lambda_{\rm DS})_{\rm FI}
=(6.08\times10^{-12},0)$ and
$(\lambda_{\rm FI},\lambda_{\rm DS})_{\rm DS}
=(4.0\times10^{-11},4.0\times10^{-9})$, respectively. 
The FI coupling is chosen separately in each case to reproduce the observed relic abundance. 
The larger FI coupling in the DS benchmark compensates for the subsequent depletion of $\chi$.

\begin{figure}[!htbp]
    \centering
    \includegraphics[width=0.95\linewidth]{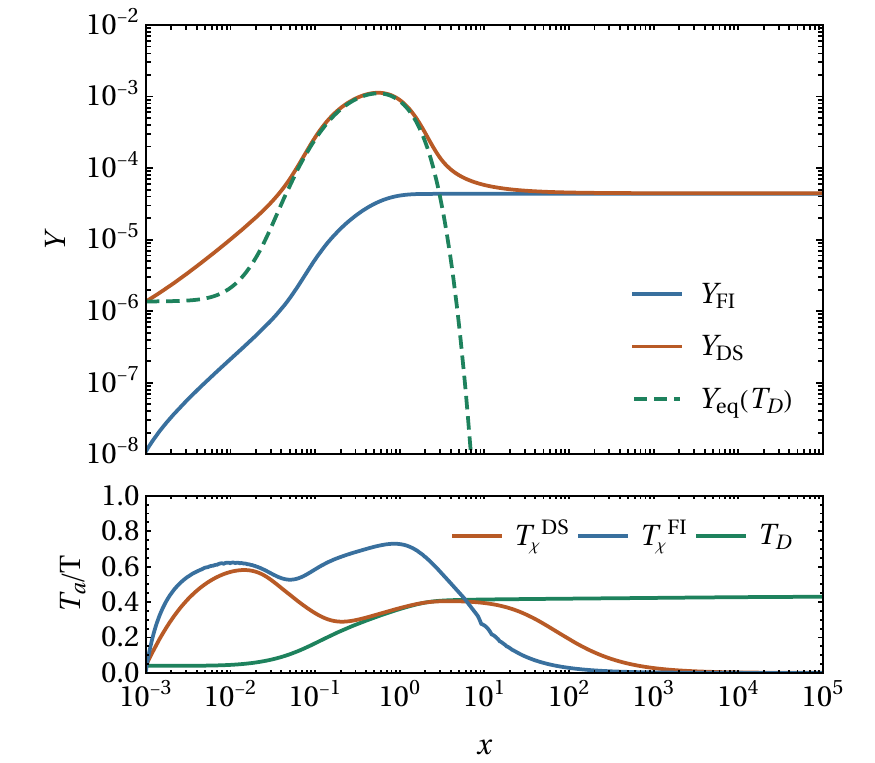}
    \caption{Chemical and thermal histories of DM with $m_\chi=10~\mathrm{keV}$ in the pure FI and dark-sector-reprocessed FI scenarios, which reproduce the same final relic abundance. Upper panel: the DM yields $Y_{\mathrm{FI}}$ and $Y_{\mathrm{DS}}$, together with the equilibrium yield $Y_{\mathrm{eq}}(T_D)$ evaluated at the dark-bath temperature. Lower panel: the pressure-based DM temperature $T_\chi/T$ in the two scenarios and the dark-bath temperature $T_D/T$ in the interacting case.}
    \label{fig:rep_abundance}
\end{figure}

The upper panel of Fig.~\ref{fig:rep_abundance}
illustrates two distinct chemical histories leading to
the same final relic abundance. In pure FI, the DM yield
increases until particle production becomes negligible.
In the DS case, the larger FI coupling initially
builds up a substantially larger DM population, with a
maximum yield of order $10^{-3}$ around $x\sim0.1$--$1$.
Subsequent net conversion into the light species reduces
the DM abundance toward its final value. Although the
yield approaches $Y_{\mathrm{eq}}(T_D)$ during part of
the evolution, this proximity does not by itself establish
equilibrium at the level of the momentum distribution.

The lower panel shows how the energy released into $\phi$
affects the thermal history. As the bath builds up,
$T_\chi$ approaches $T_D$ for a limited interval.
At later times $T_\chi/T$ falls more slowly in the DS
case than in pure FI, while $T_D/T$ varies only weakly.
The bath can therefore continue to exchange energy with the
surviving $\chi$ particles even as their yield levels off.

\subsection{Phase-space evolution and spectral hardening}
\label{subsec:rep_phase_space}

\begin{figure*}[!htbp]
    \centering
    \includegraphics[width=0.45\linewidth]{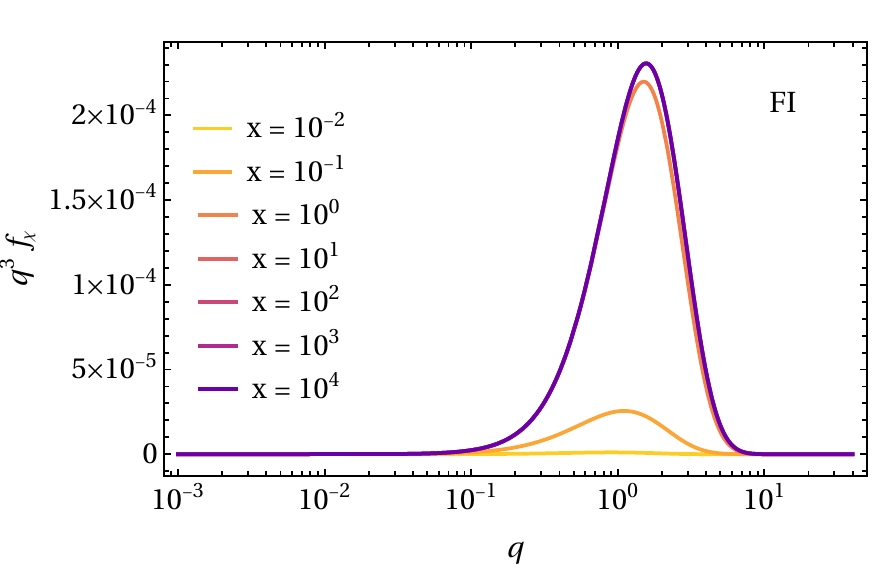}
    \includegraphics[width=0.44\linewidth]{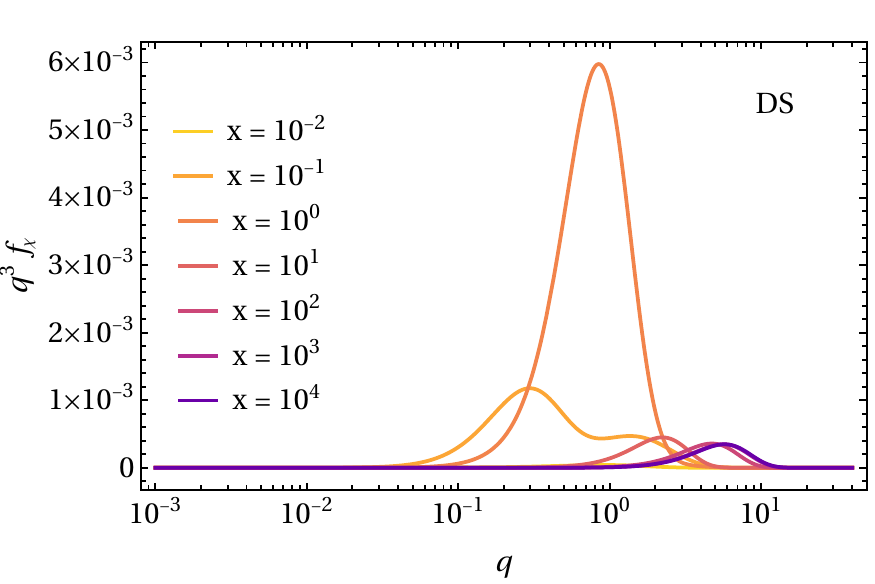}
    \caption{Evolution of the DM momentum distribution $q^3f_\chi(q,x)$ at selected values of $x=m_\chi/T$ for $m_\chi=10~\mathrm{keV}$. Left panel: pure FI. Right panel: FI with dark-sector reprocessing (DS), including chemical conversion and elastic scattering. The two panels have different vertical scales.}
    \label{fig:rep_phase_FI}
    \label{fig:rep_phase_reprocessed}
\end{figure*}

Figure~\ref{fig:rep_phase_FI} shows where the particles
contributing to the yield in Fig.~\ref{fig:rep_abundance}
lie in momentum space. With the definition of $q$ in
Eq.~\eqref{eq:comoving_momentum_definition}, the yield per
logarithmic interval is
\begin{equation}
    \frac{dY_\chi}{d\ln q}
  =\frac{45g_\chi}{4\pi^4}\,q^3 f_\chi(q,x).  
\end{equation}
The integral over $d\ln q$ thus measures the yield, while the peak locates the most populated logarithmic momentum interval.

For pure FI, the distribution builds up predominantly around $q\sim1$--$2$ and becomes stationary once particle injection ceases. 
In the presence of
dark-sector interactions, the distribution initially
develops a substantially larger amplitude, consistently
with the chemical history shown in
Fig.~\ref{fig:rep_abundance}.
The area then decreases as $\chi$ is converted into $\phi$. The peak subsequently shifts to $q\sim5$--$7$. A falling yield can therefore accompany a shift of the surviving population toward larger comoving momenta.
Dark-sector reprocessing thus modifies both the
normalization and the momentum distribution of the
initially nonthermal population, with the latter
modification persisting after the final abundance
has been established.

To quantify this evolution, we introduce the mean and RMS comoving momenta, 
\begin{equation}
\label{eq:rep_mean_momentum}
\langle q\rangle=\frac{\int dq\,q^3f_\chi(q)}{\int dq\,q^2f_\chi(q)},
\end{equation}
and
\begin{equation}
\label{eq:rep_momentum_moments}
q_{\mathrm{RMS}}=\left(\frac{\int dq\,q^4f_\chi(q)}{\int dq\,q^2f_\chi(q)}\right)^{1/2}.
\end{equation}

\begin{figure*}[!htbp]
    \centering
    \includegraphics[width=0.435\linewidth]{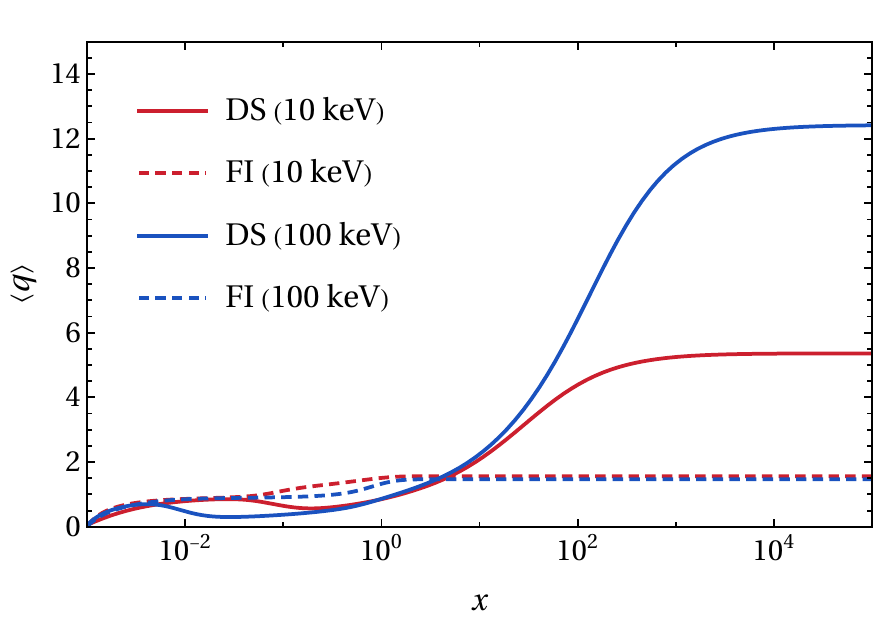}
    \quad\quad
\includegraphics[width=0.425\linewidth]{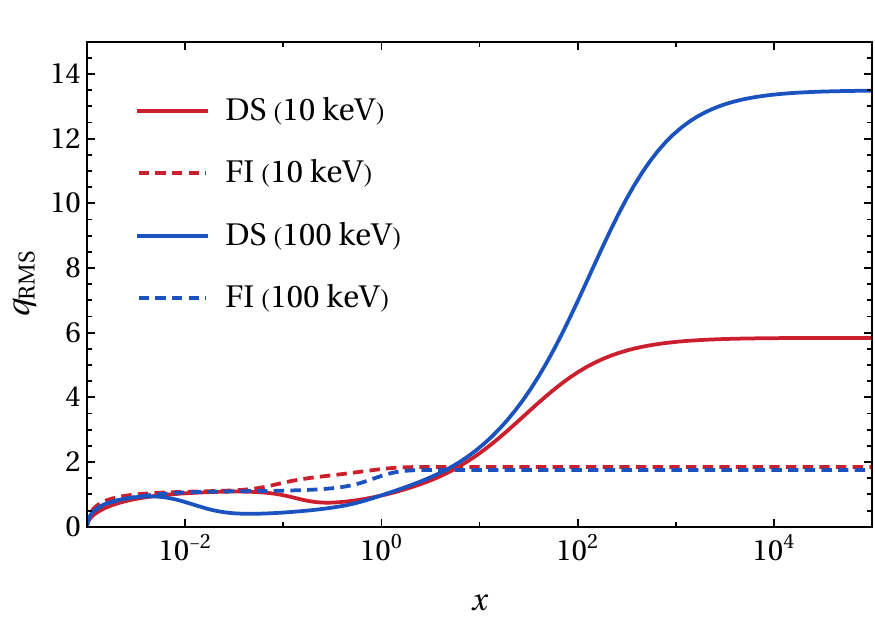}
    \caption{Evolution of the mean comoving momentum $\langle q\rangle$ (left panel) and the RMS comoving momentum $q_{\mathrm{RMS}}$ (right panel) for $m_\chi=10~\mathrm{keV}$ (red) and $100~\mathrm{keV}$ (blue). Solid curves correspond to FI with dark-sector reprocessing, while dashed curves correspond to pure FI. At each mass, the two scenarios reproduce the same final relic abundance.}
    \label{fig:rep_qmean}
    \label{fig:rep_qrms}
\end{figure*}

These normalized moments characterize the momentum scale independently 
of the overall normalization of the distribution. 
Figure~\ref{fig:rep_qmean} follows both moments for
$m_\chi=10$ and $100~\mathrm{keV}$. In pure FI they become
constant as production ends. In the dark sector interaction case, 
both moments initially rise, decrease for a finite interval,
and then grow well beyond their pure-FI values. We refer to a
decrease in $q_{\mathrm{RMS}}$ as spectral softening and an
increase as spectral hardening.

For the 10~keV benchmark, the asymptotic mean and RMS
comoving momenta are approximately 1.55 and 1.85,
respectively, for pure FI. With dark-sector reprocessing,
the corresponding values increase to approximately 5.3
and 5.8, resulting in a roughly threefold enhancement
of the RMS comoving momentum relative to pure FI. 
We also consider a heavier benchmark with
$m_\chi=100\,\mathrm{keV}$, for which
$(\lambda_{\rm FI},\lambda_{\rm DS})_{\rm FI}
=(9.37\times10^{-12},0)$ and
$(\lambda_{\rm FI},\lambda_{\rm DS})_{\rm DS}
=(2.4\times10^{-10},5.2\times10^{-8})$. 
The enhancement is even more pronounced for the
this benchmark. 
In Sec.~\ref{subsec:rep_moment_analysis},
we identify the microscopic processes responsible for
the temporary decrease and subsequent increase in the
RMS comoving momentum (the change in sign of $dq_{\mathrm{RMS}}/d\ln x$).

 We compute the RMS velocity from
\begin{equation}
\label{eq:rep_velocity}
v_{\mathrm{RMS}}^2=\frac{\int dp\,p^2(p^2/E_\chi^2)f_\chi(p)}{\int dp\,p^2f_\chi(p)},
\end{equation}
and compare the two histories at the same $m_\chi$ and $T$ through
\begin{equation}
\label{eq:rep_velocity_ratio}
R_v(x)=\frac{v_{\mathrm{RMS}}^{\mathrm{DS}}(x)}{v_{\mathrm{RMS}}^{\mathrm{FI}}(x)}.
\end{equation}

\begin{figure}[!htbp]
    \centering
    \includegraphics[width=0.925\linewidth]{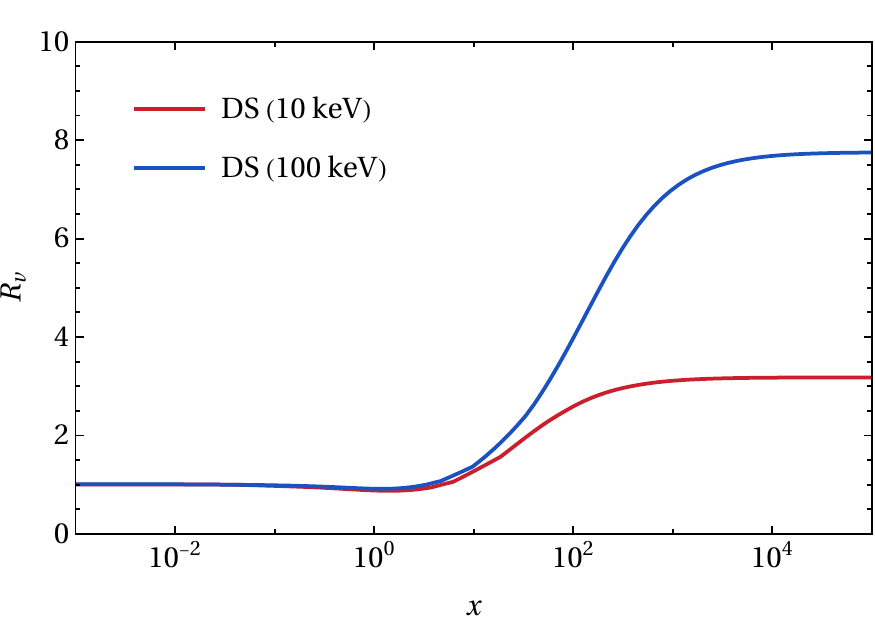}
    \caption{Evolution of the RMS velocity ratio 
    $R_v=v_{\mathrm{RMS}}^{\mathrm{rep}}/v_{\mathrm{RMS}}^{\mathrm{FI}}$ 
    for $m_\chi=10~\mathrm{keV}$ (red) and $100~\mathrm{keV}$ (blue). 
    The overlapping dashed curves represent the pure-FI reference normalized to unity, 
    while the solid curves show the effect of dark-sector reprocessing.}
    \label{fig:rep_velocity_ratio}
\end{figure}

\begin{figure}[!htbp]
    \centering
    \includegraphics[width=0.925\linewidth]{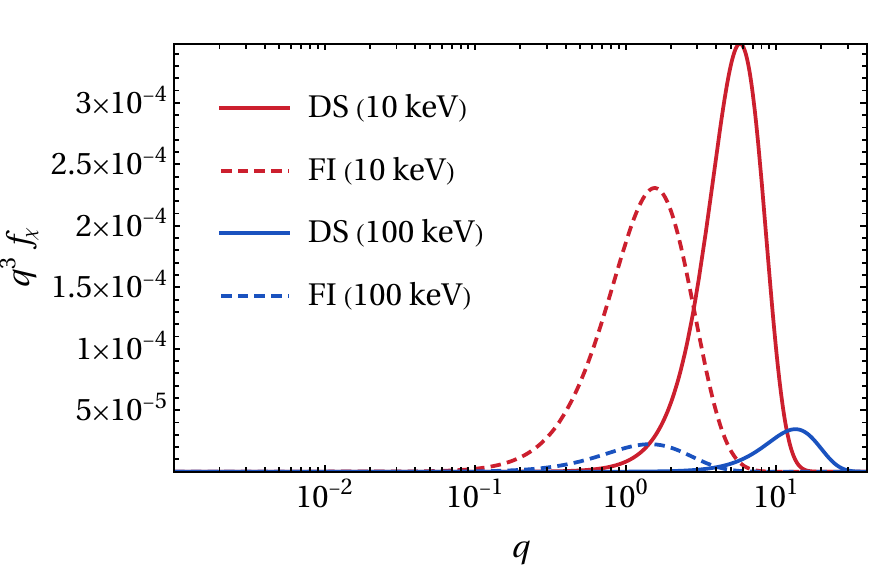}
    \caption{Final DM momentum distributions $q^3f_\chi(q)$ for $m_\chi=10~\mathrm{keV}$ 
    (red) and $100~\mathrm{keV}$ (blue). Solid and dashed curves correspond to FI 
    with dark-sector reprocessing and pure FI, respectively.  
    At each mass, both scenarios reproduce $\Omega_\chi h^2=0.12$.}
    \label{fig:rep_matched_spectra}
\end{figure}

Unlike the comoving momentum moments, the RMS velocity 
explicitly accounts for the relativistic-to-nonrelativistic transition. 
When both populations are relativistic,
$p/E_\chi\simeq1$ over most of the spectrum, so $R_v$ stays
close to unity even when the momentum distributions differ.
Figure~\ref{fig:rep_velocity_ratio} shows that the DS
populations initially exhibit mild relative cooling
around $x\sim1$, followed by a substantial enhancement
of their velocity dispersion at late times, with $R_v$ approaching
approximately $3.2$ and $7.7$ for $m_\chi=10$ and
$100~\mathrm{keV}$, respectively. 
In the nonrelativistic limit,
$v_{\mathrm{RMS}}\sim\sqrt{\langle p^2\rangle}/m_\chi$.
The rise in $R_v$ reflects slower cooling of the interacting
population relative to pure FI. Both physical speeds can
decrease as the Universe expands. 
As a supplement to Fig.~\ref{fig:rep_velocity_ratio}, 
Fig.~\ref{fig:rep_matched_spectra} compares the final
spectra. 
Dark-sector reprocessing shifts
the spectral peak toward  higher $q$.

To distinguish changes in spectral shape from this shift 
in momentum scale, we define the nonthermality indicator

\begin{equation}
\label{eq:rep_nonthermality}
\Delta_f(x)=\frac{\int dq\,q^2\left|f_\chi(q,x)-f_{\mathrm{th}}(q,x)\right|}{\int dq\,q^2f_\chi(q,x)},
\end{equation}
where $f_{\mathrm{th}}$ is a Maxwell--Boltzmann distribution matched at each epoch 
to the actual DM population in particle number and mean kinetic energy. 
The indicator measures the deviation from a matched thermal shape, 
not from equilibrium with the $\phi$ bath. A small $\Delta_f$ therefore indicates agreement with a thermal
shape.

\begin{figure}[!htbp]
    \centering
    \includegraphics[width=0.95\linewidth]{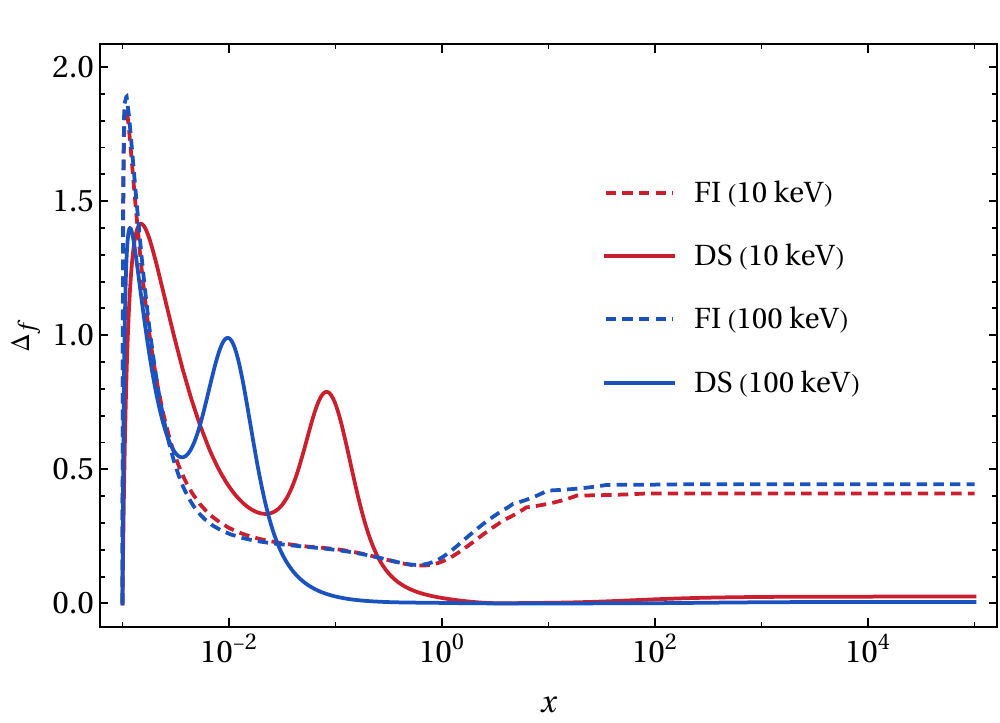}
    \caption{Evolution of the nonthermality indicator $\Delta_f$ defined in Eq.~\eqref{eq:rep_nonthermality}, 
    for $m_\chi=10~\mathrm{keV}$ (red) and $100~\mathrm{keV}$ (blue). 
    Dashed curves correspond to pure FI, while solid curves include dark-sector reprocessing. 
    The reference Maxwell--Boltzmann distribution is matched at each epoch to the particle 
    number density and mean kinetic energy of the corresponding DM population.}
    \label{fig:rep_nonthermality}
\end{figure}

{Figure~\ref{fig:rep_nonthermality} shows that the
pure FI distributions retain appreciable deviations
from the matched thermal shape, with asymptotic
values of $\Delta_f\simeq0.4$--$0.45$ for the two
benchmarks. In the presence of dark-sector
interactions, the distributions undergo transient
distortions before approaching a nearly thermal
shape, with late-time values of $\Delta_f$ at
the level of a few percent or below. 
A comparison of Figs.~\ref{fig:rep_qmean}
and~\ref{fig:rep_nonthermality} further shows that
the RMS comoving momentum continues to increase
significantly even after $\Delta_f$ has become
small. This behavior is particularly pronounced
for the $100~\mathrm{keV}$ benchmark.
In a two-source FI model, elastic DM self-scattering
can bring the spectrum closer to a Maxwell--Boltzmann
form while reducing the RMS comoving
momentum~\cite{Cervantes:2026fbk}. In our model,
$\chi\phi$ scattering allows DM to exchange energy with
the relativistic bath. A nearly thermal shape alone thus
determines neither the characteristic momentum nor its
subsequent evolution. 
To be noted, a small $\Delta_f$ does not by itself
establish kinetic equilibrium with the dark bath,
since the temperature of the matched distribution
is not constrained to coincide with $T_D$.

\subsection{Chemical and kinetic timescales}
\label{subsec:rep_timescales}

Chemical conversion and elastic scattering affect
different properties of the DM population.
The former changes the particle number and can 
also reshape the momentum distribution through
its momentum-dependent collision terms, whereas
the latter conserves the DM number while
redistributing momentum and energy. 
Although both processes arise from the same dark-sector
interaction, their efficiencies and characteristic
timescales can differ substantially during
cosmological evolution.

We compare the chemical conversion rate $\Gamma_{\mathrm{chem}}$ and the kinetic
relaxation rate $\gamma_{\chi\phi}$ (see Appendix \ref{app:interaction_rates}) with
the Hubble expansion rate $H$.
We consider $m_\chi=10~\mathrm{keV}$ and vary
the dark-sector coupling $\lambda_{\mathrm{DS}}$,
adjusting $\lambda_{\mathrm{FI}}$ for each
choice of $\lambda_{\mathrm{DS}}$ to reproduce
the observed relic abundance. 
Each horizontal slice of Fig.~\ref{fig:rep_interaction_rates}
then follows a single history as $x$ increases.

\begin{figure*}[!htbp]
    \centering
        \includegraphics[width=0.475\linewidth]{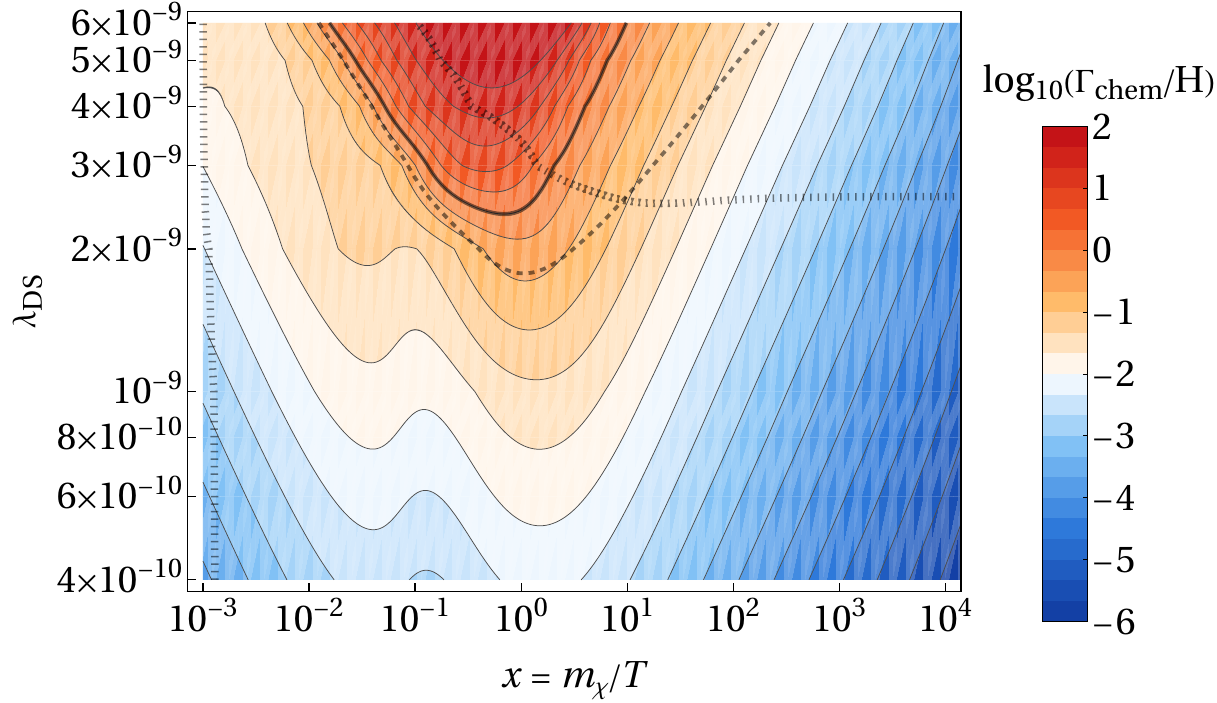}
        \quad\includegraphics[width=0.45\linewidth]{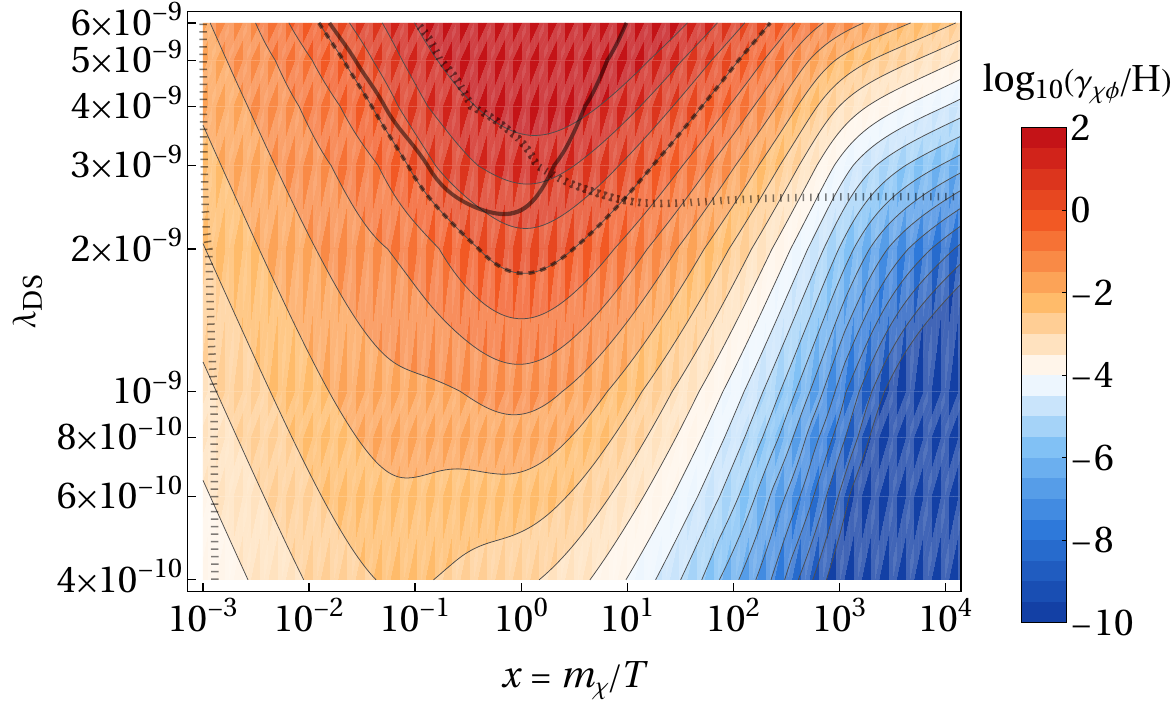}
    \caption{Chemical and kinetic rates in the $(x,\lambda_{\mathrm{DS}})$ plane for $m_\chi=10~\mathrm{keV}$ at fixed $\Omega_\chi h^2=0.12$. 
    The left and right panels show $\log_{10}(\Gamma_{\mathrm{chem}}/H)$ and 
    $\log_{10}(\gamma_{\chi\phi}/H)$, respectively. 
    The solid, dashed, and dotted black curves represent 
    $\Gamma_{\mathrm{chem}}/H=1$, $\gamma_{\chi\phi}/H=1$, and 
    $\Delta_f=0.1$, respectively.}
    \label{fig:rep_interaction_rates}
\end{figure*}

At small $\lambda_{\mathrm{DS}}$, both rates remain below
$H$. At intermediate couplings elastic relaxation can exceed
$H$ even when the chemical rate stays below it. At larger
couplings both rates exceed $H$ for a finite interval.
On the declining side of the rate curves, elastic relaxation
remains efficient longer than chemical conversion. Thus the
same quartic interaction can affect the abundance and the
momentum distribution over different intervals.

For comparison, Fig.~\ref{fig:rep_interaction_rates}
also displays the $\Delta_f=0.1$ contour,
characterizing the departure from the matched
thermal distribution discussed in
Sec.~\ref{subsec:rep_phase_space}.
This contour generally does not coincide with
either of the two rate contours. In particular,
ongoing particle injection and chemical conversion
can sustain appreciable spectral distortions
even when kinetic relaxation is efficient.
Conversely, a distribution may retain a nearly
thermal shape after the interactions responsible
for establishing it have become inefficient.

\subsection{Microscopic origin of spectral hardening
and softening}
\label{subsec:rep_moment_analysis}

The interaction rates discussed in the previous
subsection characterize the efficiency of the
individual reactions. Their effects on the
momentum distribution also depend on the momentum
regions in which particles are produced, depleted,
or redistributed. To identify the microscopic
origin of the nonmonotonic evolution observed in
Fig.~\ref{fig:rep_qmean}, we decompose the
evolution of the RMS comoving momentum into
contributions from the individual collision terms. 
We define the unnormalized momentum moments
\begin{equation}
\label{eq:moment_definition}
M_n(x)=\int_0^\infty dq\,q^{n+2}f_\chi(q,x),
\end{equation}
such that $q_{\mathrm{RMS}}^2=M_2/M_0$.
Differentiating with respect to $\ln x$ gives
\begin{equation}
\label{eq:moment_rms_derivative}
\frac{dq_{\mathrm{RMS}}}{d\ln x}
=
\frac{1}{2q_{\mathrm{RMS}}M_0}
\left(
\frac{dM_2}{d\ln x}
-q_{\mathrm{RMS}}^2
\frac{dM_0}{d\ln x}
\right).
\end{equation}

Using the phase-space Boltzmann equation
at fixed comoving momentum,
Eq.~\eqref{eq:fBE_comoving_x}, the evolution
of each moment can be expressed as
\begin{equation}
\label{eq:moment_collision_evolution}
\begin{aligned}
\frac{dM_n}{d\ln x}
&=
\int_0^\infty dq\,q^{n+2}
\left.
\frac{\partial f_\chi}{\partial\ln x}
\right|_q
\\
&=
\sum_a\frac{1}{\bar H}
\int_0^\infty dq\,q^{n+2}
\frac{C_a[f_\chi]}{E_\chi},
\end{aligned}
\end{equation}
where $a$ labels the individual collision
processes, with the forward and inverse chemical
reactions treated separately.

Substituting Eq.~\eqref{eq:moment_collision_evolution}
into Eq.~\eqref{eq:moment_rms_derivative}, we obtain
\begin{equation}
\label{eq:moment_process_sum}
\frac{dq_{\mathrm{RMS}}}{d\ln x}
=
\sum_a K_a,
\end{equation}
where
\begin{equation}
\label{eq:moment_process_contribution}
K_a=
\frac{1}{2\bar H q_{\mathrm{RMS}}M_0}
\int_0^\infty dq\,q^2
\left(q^2-q_{\mathrm{RMS}}^2\right)
\frac{C_a[f_\chi]}{E_\chi}
\end{equation}
quantifies the instantaneous contribution of
process $a$ to the evolution of the RMS
comoving momentum.

The factor $q^2-q_{\mathrm{RMS}}^2$ reflects
the change in both the second momentum moment
and the particle number. In particular, the
preferential production of particles with
momenta above the RMS momentum, or the removal
of particles with momenta below it, contributes
to spectral hardening. The opposite processes
contribute to spectral softening. In resonant
annihilation, for example, the sign of this effect
depends on the momentum range depleted~\cite{Binder:2017rgn}.
Sommerfeld-enhanced annihilation at low relative
velocities can preferentially deplete slow particles
and increase the mean squared comoving
momentum~\cite{Binder:2017lkj}.
For elastic scattering, the zeroth moment of
the collision term vanishes by particle-number
conservation, and its contribution arises
entirely from momentum redistribution.

We define the net chemical contribution as
\begin{equation}
\label{eq:moment_DS_contribution}
K_{\mathrm{chem}}
\equiv
K_{\chi\chi\rightarrow\phi\phi}
+
K_{\phi\phi\rightarrow\chi\chi}.
\end{equation}
The total contribution is therefore
\begin{equation}
\label{eq:moment_total_contribution}
\begin{aligned}
K_{\mathrm{Total}}
&=K_{\mathrm{FI}}+K_{\mathrm{chem}}
+K_{\mathrm{scatt}}
\\
&=\frac{dq_{\mathrm{RMS}}}{d\ln x},
\end{aligned}
\end{equation}
where $K_{\mathrm{scatt}}$ denotes the contribution
from elastic scattering.
A positive (negative) value of $K_{\mathrm{Total}}$
corresponds to spectral hardening (softening).

This decomposition allows us to identify the competition among the individual
processes, we introduce their signed relative
contributions,
\begin{equation}
\label{eq:moment_relative_contribution}
P_a=
\frac{K_a}{\displaystyle\sum_b|K_b|}
\times100\%,
\end{equation}
where the sum runs over FI injection, forward
and inverse chemical conversion, and elastic 
scattering. 
Figures~\ref{fig:rep_qmean} and~\ref{fig:rep_moment_relative} together show three stages.

\begin{figure}[!htbp]
    \centering
    \includegraphics[width=0.95\linewidth]{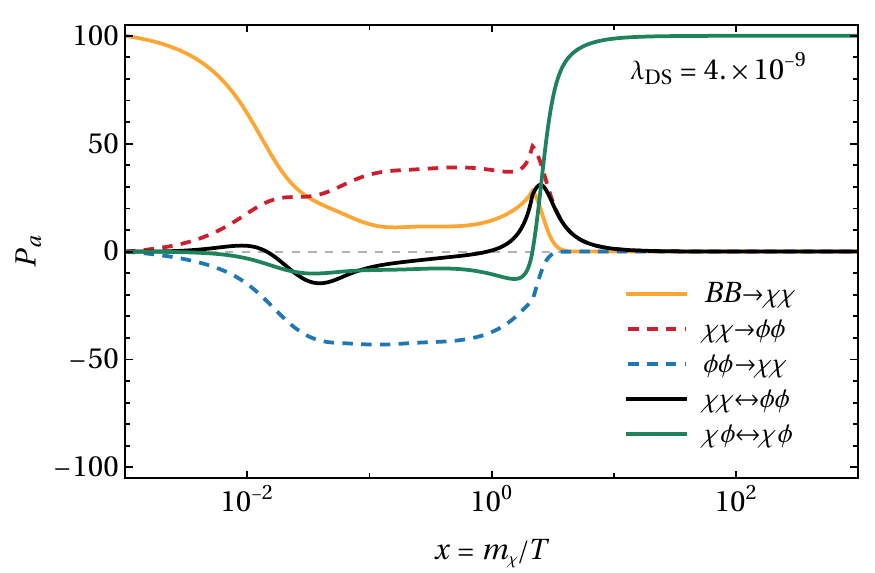}
    \caption
    {Signed relative contributions $P_a$ to the instantaneous evolution 
    of $q_{\mathrm{RMS}}$ for the interacting benchmark $m_\chi=10~\mathrm{keV}$, 
    $\lambda_{\mathrm{FI}}=4.0\times10^{-11}$, 
    and $\lambda_{\mathrm{DS}}=4.0\times10^{-9}$. 
    The orange, red dashed, blue dashed, and green 
    curves represent FI, forward chemical conversion, 
    inverse chemical conversion, and elastic scattering, 
    respectively. The black curve denotes the sum of 
    the forward and inverse chemical contributions. 
   }
    \label{fig:rep_moment_relative}
\end{figure}

\begin{itemize}

\item \textit{Injection-dominated stage.}

At early times, FI drives the rise in $q_{\mathrm{RMS}}$, 
while the dark-sector reactions remain subdominant.

\item \textit{Competition and transient softening.}

For our contact interaction with $m_\phi=0$,
Eqs.~\eqref{eq:pair_collision_reduced}
and~\eqref{eq:massless_chemical_rate} give a loss rate
per particle proportional to $1/E_\chi$ at fixed $x$.
Forward conversion thus preferentially removes low-momentum
particles and contributes positively to $dq_{\mathrm{RMS}}/d\ln x$.
As the dark bath builds up, inverse conversion ($\phi\phi\to\chi\chi$) adds particles
with a smaller mean $q^2$ than the existing population.
For a finite interval this contribution and elastic scattering
together outweigh the positive contributions from injection
and forward conversion, and the spectrum softens.
At the end of this dip, $q_{\mathrm{RMS}}$ reaches a local
minimum while
$K_{\mathrm{scatt}}$ is still negative.

\item \textit{Renewed hardening and late kinetic
redistribution.}

Continued FI injection
overcomes the net softening from conversion and scattering,
so the spectrum begins to harden again. Only later does
$K_{\mathrm{scatt}}$ change sign. By the time the interacting
population overtakes pure FI in RMS speed
(Fig.~\ref{fig:rep_velocity_ratio}), elastic scattering
dominates the remaining increase in $q_{\mathrm{RMS}}$.

The relativistic nature of the $\phi$ bath helps
explain the late positive contribution from elastic
scattering. Freely redshifting nonrelativistic DM
cools as $T_\chi\propto a^{-2}$, whereas
$T_D\propto a^{-1}$ for a relativistic bath with
negligible net energy injection. A bath initially
colder than the injected DM can therefore transfer
energy to it at later times if elastic scattering
remains efficient. In the limiting case of kinetic
equilibrium, $T_\chi\simeq T_D$, this gives
$q_{\mathrm{RMS}}\propto a^{1/2}$ under the entropy
approximation of Sec.~III
\cite{Bringmann:2016ilk,Binder:2017rgn}.

In our scenario, both $f_\chi$ and $T_D$ evolve
during FI and chemical conversion. The resulting
enhancement over pure FI depends on when elastic
scattering changes from cooling to heating the DM
population and how long energy exchange persists.
As the collision terms become negligible,
$P_{\mathrm{scatt}}$ can remain close to $100\%$
while the absolute change in momentum tends to zero.

\end{itemize}

We next ask how the sequence of softening and hardening depends on $\lambda_{\rm DS}$.
Figure~\ref{fig:rep_moment_total} shows the signed derivative $K_{\rm Total}$ for the coupling scan in Fig. \ref{fig:rep_interaction_rates}.

At weak coupling the momentum grows during injection and
changes little thereafter. At larger couplings, a horizontal
slice through the blue region passes from positive to negative
$K_{\mathrm{Total}}$ and back to positive values. The transient
softening found in the benchmark thus occurs over a range
of couplings. The subsequent hardening extends to larger $x$
as the coupling increases.

The boundaries of the blue region mark cancellations among
the signed contributions in Eq.~\eqref{eq:moment_total_contribution}.
They generally lie away from both the rate contours and the 
$\Delta_f=0.1$ contour.

\begin{figure}[!htbp]
    \centering
    \includegraphics[width=0.975\linewidth]{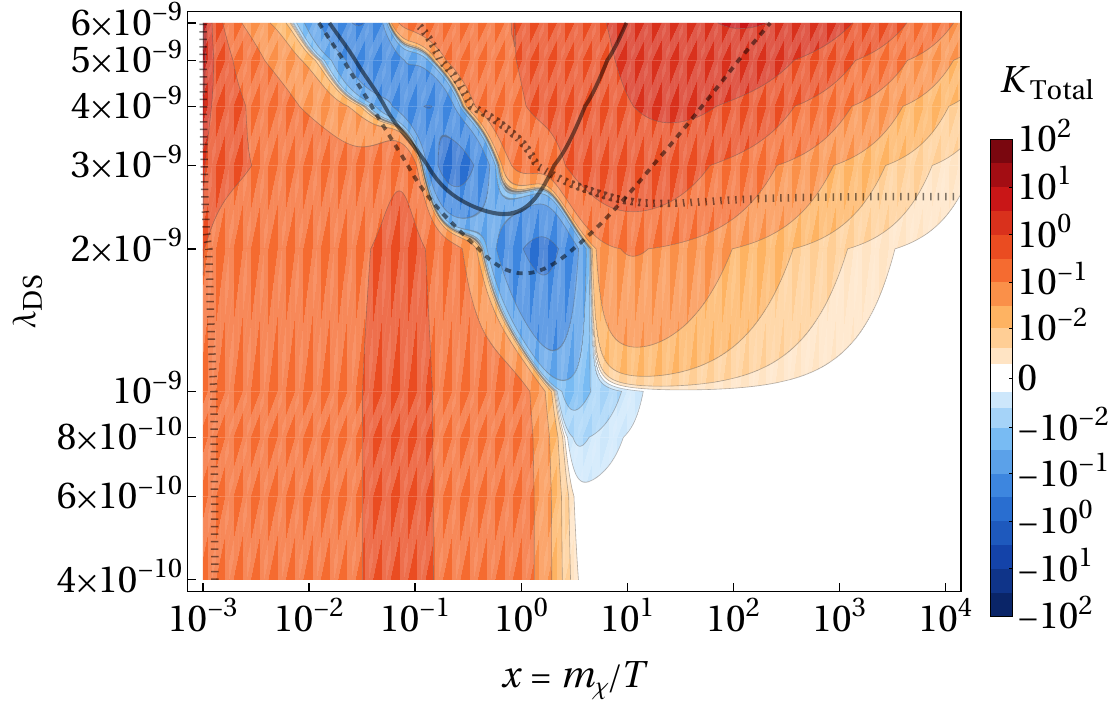}
    \caption{
    Net change of the RMS comoving momentum per logarithmic interval in $x$, 
    $K_{\mathrm{Total}}=dq_{\mathrm{RMS}}/d\ln x$, along the coupling scan of 
    Fig.~\ref{fig:rep_interaction_rates}. Red and blue regions correspond to increasing 
    and decreasing RMS comoving momentum, respectively, with the color scale indicating the magnitude. 
    The solid, dashed, and dotted contours have the same definitions as in 
    Fig.~\ref{fig:rep_interaction_rates}.}
    \label{fig:rep_moment_total}
\end{figure}

\subsection{Velocity enhancement after abundance stabilization}
\label{subsec:rep_beyond_freezeout}

The separation of chemical and kinetic decoupling is
familiar from thermal freeze-out. In the present scenario,
chemical conversion populates a relativistic $\phi$ bath
that can continue to exchange momentum with the surviving
DM particles after their abundance has nearly stabilized.
We now quantify the effect of this residual momentum
exchange on the late-time DM velocity dispersion. 
We consider the DM mass range
\begin{equation}
\label{eq:rep_velocity_mass_range}
5~\mathrm{keV}\leq m_\chi\leq1~\mathrm{MeV}.
\end{equation}
We fix the FI coupling at
$\lambda_{\mathrm{FI}}=10^{-9}$ and adjust
$\lambda_{\mathrm{DS}}$ at each DM mass to reproduce
the observed relic abundance.

Let $x_N$ denote the epoch at which the DM yield
stabilizes within the adopted numerical tolerance,
and $x_f$ the late epoch at which the comoving
momentum distribution becomes effectively stationary.
To isolate the effect of interactions after $x_N$,
we construct a reference distribution by allowing
the DM population at $x_N$ to redshift freely on
the same cosmological background,
\begin{equation}
\label{eq:rep_free_redshifting}
f_\chi^{\mathrm{free}}(q,x)
=f_\chi^{\mathrm{DS}}(q,x_N),
\qquad x\geq x_N.
\end{equation}
The two distributions therefore share the same
production and interaction history up to $x_N$. 
We define the fractional enhancement in the final RMS speed relative to this freely redshifting distribution as
\begin{equation}
\label{eq:rep_late_velocity_enhancement}
\delta_v^{\mathrm{late}}
\equiv
\left.
\frac{v_{\mathrm{RMS}}^{\mathrm{DS}}}
     {v_{\mathrm{RMS}}^{\mathrm{free}}}
\right|_{x=x_f}-1.
\end{equation}
Since DM is nonrelativistic at $x_f$, this quantity can also be expressed as
\begin{equation}
\label{eq:rep_late_momentum_enhancement}
\delta_v^{\mathrm{late}}
\simeq
\frac{q_{\mathrm{RMS}}(x_f)}
     {q_{\mathrm{RMS}}(x_N)}-1.
\end{equation}
It thus measures the fractional growth of the RMS comoving momentum after abundance stabilization.

\begin{figure}[!htbp]
    \centering
    \includegraphics[width=0.95\linewidth]{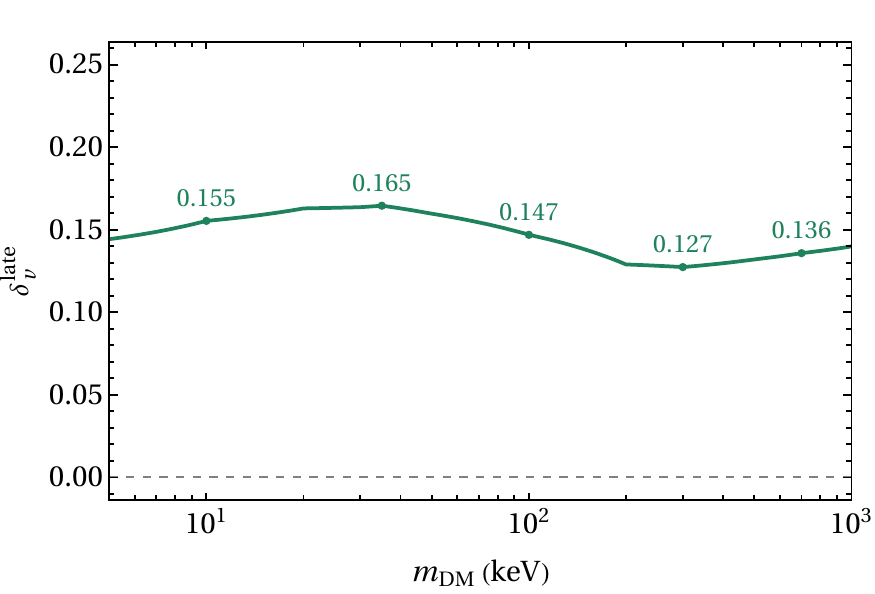}
    \caption{
    Fractional enhancement of the late-time DM RMS
    speed, $\delta_v^{\mathrm{late}}$, due to
    interactions after abundance stabilization,
    as a function of the DM mass $m_\chi$.
    The reference distribution is obtained by freely
    redshifting the DM distribution from $x_N$ to $x_f$.
    The FI coupling is fixed at
    $\lambda_{\mathrm{FI}}=10^{-9}$, while
    $\lambda_{\mathrm{DS}}$ is adjusted at each
    DM mass to reproduce the observed relic abundance
    $\Omega_\chi h^2=0.12$.
    }
    \label{fig:mass-ratio}
\end{figure}

Figure~\ref{fig:mass-ratio} shows that
$\delta_v^{\mathrm{late}}$ remains positive
throughout the mass range considered, with values
between approximately $13\%$ and $17\%$.
Despite the variation of the DM mass over more than
two orders of magnitude, the fractional enhancement
exhibits only a weak mass dependence along this
benchmark trajectory.

The positive enhancement is consistent with the
late-time dominance of elastic scattering identified
in Sec.~\ref{subsec:rep_moment_analysis}.
Continued momentum exchange with the relativistic
$\phi$ bath slows the cooling of the DM population,
leading to a larger final velocity dispersion than
would be inferred from free redshifting after $x_N$.
An accurate determination of the cosmological
warmness of DM in this scenario therefore requires
following its momentum distribution beyond the
epoch of abundance stabilization.

\subsection{Dark radiation from dark-sector reprocessing}
\label{subsec:rep_dark_radiation}

The conversion $\chi\chi\to\phi\phi$ populates a bath of
massless particles that subsequently exchanges energy
and momentum with the surviving DM. The energy density
of this bath contributes to the radiation density at
recombination. For a single real scalar with the energy
density given in Eq.~\eqref{eq:phi_energy_pressure},
the corresponding contribution after electron--positron
annihilation is
\begin{equation}
\label{eq:rep_delta_neff_late}
\begin{aligned}
\Delta N_{\mathrm{eff}}^\phi
&\equiv \frac{\rho_\phi}{\rho_{\nu,1}^{\mathrm{ref}}}
 = \frac{4}{7}\left(\frac{11}{4}\right)^{4/3}
   \left(\frac{T_D}{T_\gamma}\right)^4 \\
&\simeq 2.20\left(\frac{T_D}{T_\gamma}\right)^4,
\end{aligned}
\end{equation}
where $\rho_{\nu,1}^{\mathrm{ref}}$ is the energy density
of one massless neutrino species at the standard
temperature $T_\nu=(4/11)^{1/3}T_\gamma$.
After electron--positron annihilation, we identify
the visible-sector temperature $T$ with the photon
temperature $T_\gamma$.

For the two DS benchmarks considered in this work,
we obtain $\Delta N_{\mathrm{eff}}^\phi=0.071$ and
$0.094$ for $m_\chi=10~\mathrm{keV}$ and
$100~\mathrm{keV}$, respectively.\footnote{
Here $\Delta N_{\mathrm{eff}}^\phi$ accounts only for
the contribution of the light dark-sector species $\phi$
within our effective FI description. Additional
contributions from a specific UV-realization
of the visible-sector portal are model dependent
and are not included.}

At fixed energy density, free-streaming dark radiation
and a tightly coupled radiation fluid affect cosmological
perturbations differently~\cite{Brinckmann:2022ajr}.
For self-interacting dark radiation (SIDR) in the fluid
limit, in the absence of DM--radiation scattering,
the combined analysis of ACT DR6, Planck, CMB lensing,
and DESI BAO data yields
$\Delta N_{\mathrm{eff}}<0.134$ at $95\%$ C.L.
~\cite{AtacamaCosmologyTelescope:2025nti},
corresponding to $T_D/T_\gamma\lesssim0.50$
for a single real scalar.
Both benchmarks lie below this reference value.
Since $\phi$ also scatters with $\chi$ in our model,
we use the SIDR bound as a reference for the additional
radiation density rather than a direct constraint
on our scenario.

\section{DM Warmness}
\label{sec:warmness}

The preceding section establishes that 
the chemical and kinetic history determines the
speed of the surviving DM particles and the energy stored
in the relativistic $\phi$ bath. 
We now connect these results to the warmness of the surviving DM population.

How much does dark-sector reprocessing change the physical DM
mass required to attain a given late-time velocity dispersion? 
To address this question, we associate each FI solution with
a thermal relic that has the same rest-mass density and RMS velocity. We denote the mass of this
relic by $m_{\mathrm{WDM}}^{\mathrm{eq}}$. This definition
allows us to compare the two production histories of
Sec.~\ref{sec:phase_space_reprocessing} using the thermal
WDM mass as a common measure of cosmological
warmness~\cite{DEramo:2020gpr,Decant:2021mhj,DEramo:2025jsb}.

Following the convention used for thermal WDM mass
bounds~\cite{DEramo:2025jsb}, we take as our reference
a fermion with $g_{\mathrm{WDM}}=2$ that decoupled while
relativistic with vanishing chemical potential. 
At the matching epoch, we denote the mass and temperature
parameter of the equivalent thermal relic by
$M\equiv m_{\mathrm{WDM}}^{\mathrm{eq}}$ and
$\Theta\equiv T_{\mathrm{WDM}}^{\mathrm{eq}}(T_f)$, respectively.
The temperature parameter $\Theta$ sets the momentum scale
of the distribution $f_{\mathrm{WDM}}(p)=[\exp(p/\Theta)+1]^{-1}$
and redshifts as $a^{-1}$ after decoupling.

For each FI solution $f_\chi(p,x_f)$, with $x_f=m_\chi/T_f$,
we determine $M$ and $\Theta$ by numerically solving
\begin{equation}
\label{eq:equivalent_WDM_mass}
\begin{aligned}
M n_{\mathrm{WDM}}(\Theta) &= m_\chi n_\chi(x_f),\\
v_{\mathrm{rms}}^{\mathrm{WDM}}(M,\Theta)
&= v_{\mathrm{rms}}^\chi(x_f).
\end{aligned}
\end{equation}
We evaluate the number densities and RMS speeds using
Eqs.~\eqref{eq:chi_phase_space_moments} and~\eqref{eq:rep_velocity}
with the corresponding masses, distributions, and internal
degrees of freedom,retaining the exact speed $p/E$ for both
species.

In the nonrelativistic limit, the velocity condition
reduces to matching $\sqrt{\langle p^2\rangle}/m$
for the two populations at the same epoch, as in
Ref.~\cite{Kamada:2019kpe}. At fixed relic abundance
and photon temperature, $n_{\mathrm{WDM}}\propto\Theta^3$
implies $\Theta\propto M^{-1/3}$ and hence
$v_{\mathrm{rms}}^{\mathrm{WDM}}\propto\Theta/M\propto M^{-4/3}$.
A larger late-time RMS speed therefore corresponds to a
smaller velocity-equivalent WDM mass.

Figure~\ref{fig:wdmmass} shows the velocity-equivalent
thermal WDM mass as a function of $m_\chi$ for the
same parameter scan as in Fig.~\ref{fig:mass-ratio}.
At fixed DM mass and relic abundance, dark-sector
reprocessing lowers $m_{\mathrm{WDM}}^{\mathrm{eq}}$
throughout the mass range considered.
The fractional reduction is more pronounced at lower
DM masses, consistent with the larger velocity
enhancement shown in Fig.~\ref{fig:mass-ratio}.
For example, at $m_\chi=100~\mathrm{keV}$, the
equivalent WDM mass decreases from approximately
$9.8~\mathrm{keV}$ for pure FI to $4.0~\mathrm{keV}$
with dark-sector reprocessing.

\begin{figure}[!htbp]
    \centering
    \includegraphics[width=0.98\linewidth]{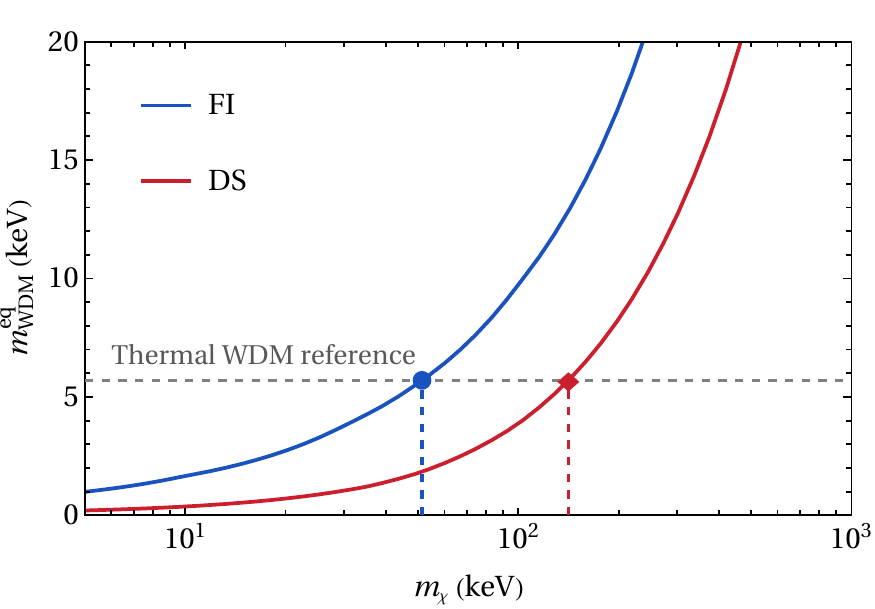}
    \caption{
Velocity-equivalent thermal WDM mass as a function
of the physical DM mass $m_\chi$ for pure FI (blue)
and DS case (red).
The parameter choices are the same as in
Fig.~\ref{fig:mass-ratio}, with both scenarios
reproducing $\Omega_\chi h^2=0.12$.
The horizontal dashed line denotes the reference
thermal WDM mass of $5.7~\mathrm{keV}$
\cite{Irsic:2023equ}.
The corresponding physical DM masses are approximately
$51.4~\mathrm{keV}$ and $139.1~\mathrm{keV}$,
respectively, as indicated by the vertical dashed lines.
}
\label{fig:wdmmass}
    \label{fig:wdmmass}
\end{figure}

As a reference, we adopt the $95\%$ C.L. lower limit
of $5.7~\mathrm{keV}$ on the mass of a thermal WDM
relic from the Lyman-$\alpha$ forest analysis of
Ref.~\cite{Irsic:2023equ}.
As indicated by the intersections with the horizontal
dashed line in Fig.~\ref{fig:wdmmass}, matching the
late-time RMS speed of this thermal relic requires
a physical DM mass of approximately $51.4~\mathrm{keV}$
for pure FI and $139.1~\mathrm{keV}$ with dark-sector
reprocessing.
Along the benchmark trajectory considered, dark-sector
reprocessing thus increases the DM mass required to
attain the same cosmological warmness by a factor
of about $2.7$.

The late-time RMS speed alone does not fix the matter
transfer function, which can retain information about the
shape of the distribution~\cite{Decant:2021mhj,DEramo:2025jsb}.
For light FI DM with elastic self-scattering, small-scale
power also depends on when self-scattering becomes
inefficient~\cite{Huo:2019bjf}. In models with dark radiation,
momentum exchange between DM and radiation can further
suppress the growth of perturbations~\cite{Archidiacono:2019wdp}.
Translating the thermal reference into a Lyman-$\alpha$
bound on our model would therefore require a calculation
of the coupled cosmological perturbations.

\section{Conclusions}
\label{sec:conclusions}

In this work, we have investigated how dark-sector interactions
reshape the phase-space distribution of freeze-in DM by solving
the momentum-dependent Boltzmann equation for $\chi$
together with the dark-sector energy equation.
The individual collision terms reveal distinct
contributions to the evolution of the DM momentum
distribution. Forward conversion preferentially
removes low-momentum particles, while elastic
scattering initially softens the spectrum and
subsequently slows the cooling of nonrelativistic
DM through energy exchange with the relativistic
$\phi$ bath. The cumulative effect of these processes
can substantially enhance the late-time velocity
dispersion at fixed DM mass and relic abundance. 
Along the parameter trajectories considered, the physical
DM mass required to match the late-time RMS velocity of a
$5.7~\mathrm{keV}$ thermal WDM relic increases from about
$51.4 ~\mathrm{keV}$ for pure FI to $139.1~\mathrm{keV}$ with
dark-sector reprocessing.

Our results illustrate how the chemical depletion of a
nonthermal DM population can generate a dark radiation
bath that slows the cooling of the surviving particles,
thereby modifying the DM mass--warmness relation even
for a relatively modest contribution to the radiation
density.
The same collision-term analysis can be applied to other
production scenarios in which dark-sector reactions
reshape the DM momentum distribution during or after
production.

\section*{Acknowledgements}
This work was supported by the Natural Science Foundation of Shandong province under the Grant Nos. ZR2025MS02, ZR2025QA20, 
by the national Natural Science Foundation of China under Grant Nos. 12675141,12275232, 
and by the State Key laboratory of Dark Matter Physics.

\appendix

\section{Number-changing collision kernels}
\label{app:number_changing}

For $\chi(p_1)\chi(p_2)\leftrightarrow B(p_3)B(p_4)$, we use
$d\Pi_i=d^3\boldsymbol p_i/[(2\pi)^3\,2E_i]$.
The collision term in Eq.~\eqref{eq:FI_collision_reduced} follows from
\begin{equation}
\label{eq:general_fBE_collision}
\begin{aligned}
\frac{C_{\rm FI}(p_1)}{E_1}
={}&\frac{1}{2!}\frac{\lambda_{\rm FI}^2}{2E_1}
\int d\Pi_2\,d\Pi_3\,d\Pi_4\\
&\times(2\pi)^4\delta^{(4)}(p_1+p_2-p_3-p_4)\\
&\times\big[f_B(p_3)f_B(p_4)-f_\chi(p_1)f_\chi(p_2)\big].
\end{aligned}
\end{equation}
The factor $1/2!$ accounts for the identical $B$ particles.
The momentum of one $\chi$ is fixed, so the $\chi\chi$
pair carries no additional symmetry factor.

With $s=(p_1+p_2)^2$, integration over the two bath
momenta gives the rate 
\begin{equation}
\label{eq:pair_rate_kernel}
(\sigma v_{\rm M})_{\rm FI}
=\frac{\lambda_{\rm FI}^2}{64\pi E_1E_2}
\sqrt{1-\frac{4m_B^2}{s}}\,\Theta(s-4m_B^2),
\end{equation}
where $v_{\rm M}$ is the M\o ller velocity of the two
DM particles. For the angle $\theta$ between their
momenta, we define
\begin{equation}
\label{eq:pair_angular_average}
\langle\sigma v_{\rm M}\rangle_{\theta,{\rm FI}}
=\frac12\int_{-1}^1 d(\cos\theta)\,
(\sigma v_{\rm M})_{\rm FI}.
\end{equation}
Here $s=2m_\chi^2+2E_1E_2-2p_1p_2\cos\theta$, with
$p_i=|\boldsymbol p_i|$ in the radial integrals. Using
$ds=-2p_1p_2\,d(\cos\theta)$, we obtain the limits
\begin{equation}
\label{eq:pair_limits}
\begin{aligned}
s_\pm&=2m_\chi^2+2E_1E_2\pm2p_1p_2,\\
s_{\rm low}&=\max\{s_-,4m_B^2\},\qquad s_{\rm high}=s_+.
\end{aligned}
\end{equation}
The rate vanishes for $s_+\leq4m_B^2$. Otherwise,
\begin{equation}
\label{eq:pair_average_analytic}
\begin{aligned}
\langle\sigma v_{\rm M}\rangle_{\theta,{\rm FI}}
={}&\frac{\lambda_{\rm FI}^2}{256\pi p_1p_2E_1E_2}\\
&\times\big[\mathcal I_{\rm FI}(s_{\rm high})
-\mathcal I_{\rm FI}(s_{\rm low})\big],
\end{aligned}
\end{equation}
where
\begin{equation}
\label{eq:pair_antiderivative}
\begin{aligned}
\mathcal I_{\rm FI}(s)
={}&\sqrt{s(s-4m_B^2)}\\
&-4m_B^2\operatorname{artanh}
\!\left(\sqrt{1-4m_B^2/s}\right).
\end{aligned}
\end{equation}
For $p_1p_2=0$ we use Eq.~\eqref{eq:pair_angular_average}.

For the conversion term in Eq.~\eqref{eq:DS_collision_reduced},
we set
$\lambda_{\rm FI}\to\lambda_{\rm DS}$ and $m_B\to m_\phi$
in Eq.~\eqref{eq:pair_rate_kernel}. For $m_\phi=0$ the
kernel is independent of the angle, giving
\begin{equation}
\label{eq:massless_chemical_rate}
\langle\sigma v_{\rm M}\rangle_{\theta,{\rm DS}}
=\frac{\lambda_{\rm DS}^2}{64\pi E_1E_2}.
\end{equation}

\section{Elastic scattering kernel}
\label{app:elastic_scattering}

For $\chi(p)+\phi(k)\leftrightarrow
\chi(\tilde p)+\phi(\tilde k)$, we define the energy
and momentum transferred to the DM particle by
\begin{equation}
\label{eq:scat_transfer}
q_0=\tilde E-E,\qquad
Q=|\tilde{\boldsymbol p}-\boldsymbol p|.
\end{equation}
The incoming and outgoing bath energies obey
$\tilde\omega=\omega-q_0$. Hence the MB weights satisfy
$f_\phi(\tilde k)=e^{q_0/T_D}f_\phi(k)$.
Factoring $e^{q_0/(2T_D)}$ out of the gain and loss
terms gives the kernel in Eq.~\eqref{eq:scat_collision_final}
before angular averaging,
\begin{equation}
\label{eq:scat_W_definition}
\begin{aligned}
W_\phi(\boldsymbol p,\tilde{\boldsymbol p};T_D)
={}&\frac{\lambda_{\rm DS}^2e^{q_0/(2T_D)}}{4E\tilde E}
\int d\Pi_k\,d\Pi_{\tilde k}\\
&\times(2\pi)^4\delta^{(4)}(p+k-\tilde p-\tilde k)
\,e^{-\omega/T_D}.
\end{aligned}
\end{equation}

We integrate over $\tilde{\boldsymbol k}$ using momentum
conservation and take $\tilde{\boldsymbol p}-\boldsymbol p$
as the polar axis. For $m_\phi=0$, the energy delta
function fixes the polar angle of $\boldsymbol k$ and
requires $\omega\geq\omega_{\min}=(Q+q_0)/2$.
The remaining bath integral is
$(8\pi Q)^{-1}\int_{\omega_{\min}}^\infty
d\omega\,e^{-\omega/T_D}$.
Its dependence on $q_0$ cancels the exponential prefactor
in Eq.~\eqref{eq:scat_W_definition}, yielding
\begin{equation}
\label{eq:scat_W_analytic}
W_\phi(\boldsymbol p,\tilde{\boldsymbol p};T_D)
=\frac{\lambda_{\rm DS}^2T_D}{32\pi E\tilde E Q}
e^{-Q/(2T_D)}.
\end{equation}

Finally, we average over the angle $\theta$ between
$\boldsymbol p$ and $\tilde{\boldsymbol p}$. Using
$Q^2=p^2+\tilde p^2-2p\tilde p\cos\theta$, we integrate
from $Q=|p-\tilde p|$ to $Q=p+\tilde p$ and obtain
\begin{equation}
\label{eq:scat_W_massless}
\begin{aligned}
\overline W_\phi(p,\tilde p;T_D)
={}&\frac{\lambda_{\rm DS}^2T_D^2}
{32\pi E\tilde E p\tilde p}\\
&\times\left[e^{-\frac{|p-\tilde p|}{2T_D}}
-e^{-\frac{p+\tilde p}{2T_D}}\right].
\end{aligned}
\end{equation}
The zero-momentum limits follow by continuity. For
$f_\chi(p)\propto e^{-E/T_D}$ the gain and loss terms in
Eq.~\eqref{eq:scat_collision_final} cancel for each pair of
momenta, as required by detailed balance.

\section{Chemical conversion and kinetic relaxation rates}
\label{app:interaction_rates}

The chemical conversion rate is defined as the average loss
rate per DM particle due to the forward chemical conversion
process $\chi\chi\rightarrow\phi\phi$, and is given by
\begin{equation}
\label{eq:chem_rate_final}
\Gamma_{\mathrm{chem}}
=
-\frac{
\displaystyle\int_0^\infty dq\,q^2
\frac{C_{\chi\chi\rightarrow\phi\phi}[f_\chi]}{E_\chi}
}{
\displaystyle\int_0^\infty dq\,q^2 f_\chi
}.
\end{equation}

The kinetic relaxation rate is defined as the instantaneous
fractional decay rate of an energy-density perturbation
around kinetic equilibrium due to elastic scattering,
at fixed dark-bath temperature $T_D$ and DM particle number.
It is given by
\begin{equation}
\label{eq:kin_rate_final}
\gamma_{\chi\phi}
=
-\frac{
\displaystyle\int_0^\infty dq\,q^2
(E_\chi-m_\chi)
\frac{C_{\rm scatt}[b]}{E_\chi}
}{
\displaystyle\int_0^\infty dq\,q^2
(E_\chi-m_\chi)b
},
\end{equation}
where $b$ denotes the number-conserving temperature
perturbation mode,
\begin{equation}
\label{eq:kin_rate_distribution_perturbation}
\begin{aligned}
b(q)={}&
e^{-(E_\chi-m_\chi)/T_D}
\\
&\times
\left[
(E_\chi-m_\chi)-
\frac{
\displaystyle\int_0^\infty dq'\,q'^2
(E'_\chi-m_\chi)e^{-(E'_\chi-m_\chi)/T_D}
}{
\displaystyle\int_0^\infty dq'\,q'^2
e^{-(E'_\chi-m_\chi)/T_D}
}
\right].
\end{aligned}
\end{equation}

\bibliography{refs}

\end{document}